\documentclass[11pt,letterpaper]{article}
\usepackage[T1]{fontenc}
\usepackage[utf8]{inputenc}
\usepackage{lmodern}
\usepackage[margin=1in]{geometry}
\usepackage{amsmath,amssymb,amsthm}
\usepackage{graphicx,booktabs}
\usepackage{microtype}
\usepackage[hidelinks]{hyperref}
\hypersetup{pdftitle={Separator-Aware Contraction for Multimodal Distribution Tracking},
  pdfauthor={Nakgyu Yang; Hiroyasu Tsukamoto; SooJean Han},pdfsubject={Selective contraction regularization for multimodal distribution tracking}}
\newtheorem{lemma}{Lemma}
\newtheorem{proposition}{Proposition}
\theoremstyle{plain}
\newtheorem{corollary}{Corollary}
\theoremstyle{definition}
\newtheorem{definition}{Definition}
\newtheorem{assumption}{Assumption}
\newcommand{\R}{\mathbb R}

\newcommand{\Tr}{\operatorname{tr}}

\allowdisplaybreaks[1]
\title{Separator-Aware Contraction for\\Multimodal Distribution Tracking}
\author{Nakgyu Yang$^{1}$ \quad Hiroyasu Tsukamoto$^{2}$ \quad SooJean Han$^{1}$\\[0.5em]
  \small $^{1}$Korea Advanced Institute of Science and Technology (KAIST), Daejeon, Republic of Korea\\
  \small $^{2}$University of Illinois Urbana-Champaign (UIUC), Urbana, IL, USA}
\date{}
\begin{document}
\maketitle

\begin{abstract}
Distribution tracking aims to guide the distribution of a population of agents toward a desired target distribution. This approach enables control over the population's location, shape, and spatial concentration without prescribing individual agent trajectories. When multiple valid target states exist, a multimodal distribution can represent both these alternatives and their assigned probability masses, allowing multiple objectives to be considered within a unified framework. A tracking velocity can be constructed using the target-relative score, which characterizes the discrepancy between the current and target distributions. Contraction penalization encourages neighboring trajectories to approach one another and can reduce noise in scores estimated from finite data. However, applying this penalty globally may also distort the motion required to preserve separation between modes. This paper proposes selectively relaxing contraction penalization in regions where these objectives conflict. Using a local quadratic model, we analyze the tradeoff between noise reduction and estimation bias and derive conditions under which selective relaxation yields lower expected score-estimation error than global penalization. Motivated by this analysis, we use pre-penalty velocity expansion as a practical proxy for selecting relaxation regions. Swarm tracking and diffusion-based trajectory generation experiments demonstrate that the proposed method mitigates performance degradation caused by global penalization while retaining the penalty elsewhere.
\end{abstract}

\section{Introduction}
\noindent
A control objective for a population of agents can be expressed through a desired distribution over time~\cite{chen2016optimal,chen2021optimal}. Collective objectives include location, shape, and the allocation of probability mass across distinct groups. Distribution tracking encodes these objectives in a target distribution without prescribing individual trajectories. The tracking velocity is constructed using the target-relative score, which compares the spatial gradients of the current and target log densities. With finite observations, different samples can produce different score estimates~\cite{wibisono2024optimal}, resulting in different implemented velocities. Contraction encourages neighboring trajectories to approach one another~\cite{lohmiller1998contraction}. Penalizing violations of this property can regularize learned dynamics, and related Jacobian-based penalties have been used to improve robustness in neural ODEs and diffusion policies~\cite{zakwan2025robust,abyaneh2026contractive}. However, multimodal targets may require nearby states to move toward different modes. We therefore study where contraction penalization helps estimation and where it interferes with the motion required for accurate tracking.

Our analysis yields three main insights. First, modal disagreement can require separator-normal expansion that conflicts with contraction near multimodal separators (Lemma~\ref{lem:modal_disagreement_score_slope} and Proposition~\ref{prop:modal_disagreement_expansion}). Second, contraction can reduce variability across finite-sample score estimates but also systematically bias them by suppressing this expansion. Our local quadratic refit analysis quantifies this tradeoff between noise reduction and estimation bias (Proposition~\ref{prop:local_risk_expansion} and Equation~\eqref{eq:localvalue}). Third, under the stated assumptions, selective relaxation can lower expected score-estimation error within a fixed score class when separator-induced bias outweighs the noise-reduction benefit lost through masking, while retaining penalization elsewhere (Proposition~\ref{prop:visible_separator_mask_dominance}). These insights motivate pre-penalty velocity expansion as a practical proxy for selecting relaxation regions.

We evaluate these theoretical predictions and their practical implications through controlled and learned-model experiments. Frozen-time experiments hold the underlying tracking problem fixed and examine how penalization changes score-estimation error across noise realizations. A two-dimensional analysis investigates the geometric correspondence between separator conflict and velocity expansion. Learned-swarm tracking and diffusion-based obstacle routing further examine whether selective relaxation mitigates multimodal performance degradation caused by global contraction while retaining penalization elsewhere. The central contribution is to identify where contraction penalization is compatible with accurate multimodal transport.

\section{Related Work}
\paragraph{Contraction and learning.}
Classical contraction theory gives differential conditions for incremental stability~\cite{lohmiller1998contraction}, while control contraction metrics extend this viewpoint to constructive nonlinear feedback design~\cite{manchester2017control}. Partial, transverse, and \(k\)-contraction generalize the contracted geometric object from full trajectories to synchronized behaviors, orbital equivalence classes, or \(k\)-dimensional volumes~\cite{wang2005partial,manchester2014transverse,wu2020kcontraction}. Learning-based work uses contraction-based constraints to fit stabilizable dynamics, construct stable modular reinforcement-learning controllers, and learn formally verifiable neural contraction metrics ~\cite{singh2021learning,song2024stable,li2025neural}. These methods primarily ask how contraction can be imposed, synthesized, or certified. Partial and transverse contraction change the geometric object or directions required to contract. Our method keeps the full-velocity contraction criterion fixed and instead selects where in state space its penalty is retained or relaxed.

\paragraph{Distribution transport and generative control.}
Distribution steering and Schr\"odinger bridges formulate control over evolving probability laws~\cite{chen2016optimal,chen2021optimal}. Score-based diffusion and flow matching parameterize generative evolution through learned time-dependent scores or velocity fields ~\cite{song2021score,lipman2023flow}. Diffusion policies extend these models to multimodal robot actions~\cite{chi2023diffusion}, including multimodal active target tracking~\cite{liu2026matt}. Stability-oriented generative dynamics include Jacobian and kinetic regularization for neural ODEs ~\cite{finlay2020train}, stability-based constructions for autonomous flow matching~\cite{sprague2024stable}, and contractive backward sampling for diffusion models and policies~\cite{tang2026contractive,abyaneh2026contractive}. Our contribution is complementary: we characterize when global contraction is incompatible with multimodal transport and evaluate a regularizer that relaxes contraction only where this conflict is detected.

\section{Preliminaries}
\subsection{Contraction of Velocity Fields}
Consider a time-varying velocity field
\begin{equation}
    \dot x = F_t(x),
\end{equation}
with Jacobian \(A_t(x):=\nabla F_t(x)\). An infinitesimal displacement \(\delta x\) between neighboring trajectories evolves according to
\begin{equation}
    \delta \dot x = A_t(x)\delta x.
\end{equation}
Let $\operatorname{sym}(A):=\frac{A+A^\top}{2}.$ The field \(F_t\) is Euclidean contracting with rate
\(\lambda>0\) on a region if
\begin{equation}
    \operatorname{sym}\nabla F_t(x) \preceq -\lambda I
    \label{eq:euclidean_contraction}
\end{equation}
throughout that region. Along any trajectory that remains in this region,
the corresponding infinitesimal displacement satisfies $\|\delta x(t)\| \le e^{-\lambda(t-s)}\|\delta x(s)\|,\  t\ge s.$

\subsection{Distribution Tracking}

Distribution tracking aims to make a population of states follow a desired probability distribution. Let \(x\in\mathbb R^d\) denote a particle or agent state, and let \(\rho_t(x)\) denote its current probability density. The target density \(p_t^\star(x)\) specifies how the states should be distributed at time \(t\). For example, \(p_t^\star\) varies with time when a swarm is required to move to a new location or change its formation.

The current density is generated by the initial distribution and the dynamics actually applied to the states, whereas the target specifies the desired distribution. The KL-based tracking analysis below considers deterministic state dynamics, \(\dot x=v_t(x)\), without explicit process noise. We describe distribution evolution using the continuity equations
\begin{equation}
    \begin{aligned}
        \partial_t\rho_t+\nabla\cdot(\rho_tv_t)=0,  \qquad       \partial_tp_t^\star+\nabla\cdot(p_t^\star u_t^\star)=0,
    \end{aligned}
    \label{eq:tracking_continuity_prelim}
\end{equation}
where \(v_t\) is the implemented velocity field and \(u_t^\star\) is a reference velocity transporting the target. These equations express conservation of probability as states move under the respective fields.

The objective is to construct \(v_t\) so that the current distribution remains close to the target. We measure their discrepancy using
the Kullback--Leibler (KL) divergence: 
\begin{equation}
    V_{\mathrm{KL}}(t)
    :=
    \mathrm{KL}(\rho_t\,\|\,p_t^\star)
    =
    \int \rho_t(x)
    \log\frac{\rho_t(x)}{p_t^\star(x)}\,dx.
    \label{eq:tracking_loss_prelim}
\end{equation}
The KL divergence is nonnegative and equals zero when the two densities agree almost everywhere. Thus, the objective concerns the distribution of the population, rather than convergence of every state to a single point. The following sections explain how scores estimated from samples can be used to construct tracking feedback.

\subsection{Score Estimation from Samples}

The score of a density \(p\) is its state gradient \(\nabla_x\log p(x)\). For tracking, we estimate the current--target score difference from finite samples:
\begin{equation}
    g_t(x)  :=   \nabla_x\log\rho_t(x)-\nabla_x\log p_t^\star(x)   = \nabla_x\log\frac{\rho_t(x)}{p_t^\star(x)}.
    \label{eq:relative_score_prelim}
\end{equation}

\paragraph{Classification.}
The score can be estimated by distinguishing samples from the two distributions, without reconstructing each density separately. At a fixed time \(t\), assign label \(1\) to current samples \(x_i\sim\rho_t\) and label \(0\) to target samples \(y_j\sim p_t^\star\). With balanced classes, a scalar neural-network logit \(f_\theta\) trained by binary cross-entropy estimates the log-density ratio:
\begin{equation}
    f_\theta(x)\approx\log\frac{\rho_t(x)}{p_t^\star(x)},     \qquad     \widehat g_t(x):=\nabla_x f_\theta(x).
    \label{eq:classifier_relative_score}
\end{equation}
The swarm experiment uses this construction without requiring exact density values.

\subsection{Target-Relative Score Feedback}

Under suitable smoothness and decay or no-flux boundary conditions, differentiating \eqref{eq:tracking_loss_prelim} using the continuity equations \eqref{eq:tracking_continuity_prelim} and integrating by parts gives
\[
    \dot V_{\mathrm{KL}}(t) = \int\rho_t(x)g_t(x)^\top  \bigl(v_t(x)-u_t^\star(x)\bigr)\,dx.
\]
For a symmetric positive-definite gain \(K_t(x)\), the ideal feedback is
\begin{equation}
    v_t=u_t^\star-K_tg_t.
    \label{eq:ideal_target_relative_feedback}
\end{equation}
The reference term accounts for target motion, while the correction term reduces the distributional discrepancy. Substitution yields
\[
    \dot V_{\mathrm{KL}}(t) =-\|g_t\|_{L^2(\rho_t;K_t)}^2,
\]
where \(\langle a,b\rangle_{L^2(\rho_t;K_t)} :=\int\rho_t a^\top K_t b\,dx\) and \(\|a\|_{L^2(\rho_t;K_t)}^2:=\langle a,a\rangle_{L^2(\rho_t;K_t)}\).

The current density may be accessible only through finite observations, requiring an estimated relative score \(\widehat g_t\). Different datasets can yield different estimates even when \(\rho_t\) and \(p_t^\star\) remain fixed.

Define \(e_t:=\widehat g_t-g_t\). The implemented feedback \(v_t=u_t^\star-K_t\widehat g_t\) differs from the ideal feedback by \(-K_te_t\), giving
\begin{equation}
    \dot V_{\mathrm{KL}}(t) = -\|g_t\|_{L^2(\rho_t;K_t)}^2 - \langle g_t,e_t\rangle_{L^2(\rho_t;K_t)}.
    \label{eq:estimated_kl_interface}
\end{equation}

To isolate estimation effects, let \(\mathcal F_t\) denote the frozen-time information fixing \(\rho_t,p_t^\star,u_t^\star\), and \(K_t\). We compare different data realizations for the same underlying problem. Define $J_t := \mathbb E\!\left[\|e_t\|_{L^2(\rho_t;K_t)}^2\mid\mathcal F_t\right],$ where the expectation concerns finite-sample variability and, when applicable, training randomness. The quantity \(J_t\) measures total expected squared estimation error, including both bias and variance.

The Cauchy--Schwarz inequality gives
\begin{equation}
    \mathbb E\!\left[        \dot V_{\mathrm{KL}}(t)\mid\mathcal F_t    \right]    \le    -\|g_t\|_{L^2(\rho_t;K_t)}^2    +    \|g_t\|_{L^2(\rho_t;K_t)}\sqrt{J_t}.
    \label{eq:kl_risk_interface_prelim}
\end{equation}
Equation~\eqref{eq:kl_risk_interface_prelim} shows that reducing
\(J_t\) tightens an upper bound on the expected KL change. With the exact score \(g_t\), the gain \(K_t\) already provides the nominal decrease, so contraction is not required for ideal tracking. Its role here is instead penalization of an estimated score. The next section formulates how this penalization should be applied in multimodal tracking.

\section{Problem Formulation}
Fix a time \(t\) and condition on
\((\rho_t,p_t^\star,u_t^\star,K_t)\), suppressing this conditioning below. We estimate the unknown target-relative score \(g_t\) from finite data within a fixed score class and analyze contraction penalization through a frozen-time quadratic refit. Keeping the tracking problem and score class fixed lets us focus on how the contraction penalty changes the score estimate.

Let \(\Phi_t:\mathbb R^d\to\mathbb R^{d\times p}\) be a fixed feature map and define $\mathcal G_t:=\{\Phi_t\beta:\beta\in\mathbb R^p\}.$ Let \(g_t^\Pi=\Phi_t\beta_t^\star\) be the \(L^2(\rho_t;K_t)\)-projection of \(g_t\) onto \(\mathcal G_t\), and set $\Sigma_t := \int \rho_t(x)\Phi_t(x)^\top K_t(x)\Phi_t(x)\,dx \succ0.$ We model the finite-sample coefficient estimate as $\widetilde\beta_t=\beta_t^\star+\zeta_t, \ \mathbb E[\zeta_t]=0, \ V_{\zeta,t}:=\operatorname{Cov}(\zeta_t),$ so that \(\widetilde g_t=\Phi_t\widetilde\beta_t=g_t^\Pi+\Phi_t\zeta_t\). Projection orthogonality gives
\begin{align*}
    \lVert\Phi_t\beta-g_t\rVert_{L^2(\rho_t;K_t)}^2 &= (\beta-\beta_t^\star)^\top\Sigma_t(\beta-\beta_t^\star) + \lVert g_t^\Pi-g_t\rVert_{L^2(\rho_t;K_t)}^2.
\end{align*}
The score class may not represent the true score exactly. However, this approximation error is the same for all choices of \(\alpha\) and \(\omega\), so it does not affect their comparison. Given a fixed weight \(\omega_t:\mathbb R^d\to[0,1]\), define the contraction-penalized refit by
\begin{equation}
    \widehat\beta_{t,\alpha,\omega} := \arg\min_\beta\left\{\frac12(\beta-\widetilde\beta_t)^\top\Sigma_t(\beta-\widetilde\beta_t)+\alpha R_{t,\omega}(\beta)\right\}.
    \label{eq:statfit}
\end{equation}
Its expected score-estimation error relative to \(g_t^\Pi\) is
\begin{equation}
\begin{aligned}
    J_{t,\omega}(\alpha) := \mathbb E\!\left[\lVert\Phi_t\widehat\beta_{t,\alpha,\omega}-g_t^\Pi\rVert_{L^2(\rho_t;K_t)}^2\right] =    \mathbb E\!\left[(\widehat\beta_{t,\alpha,\omega}-\beta_t^\star)^\top \Sigma_t (\widehat\beta_{t,\alpha,\omega}-\beta_t^\star)
    \right].
\end{aligned}
\label{eq:coefficient_score_risk}
\end{equation}
For $\widehat g_t=\Phi_t\widehat\beta_{t,\alpha,\omega}$, projection orthogonality gives
\[
J_t=J_{t,\omega}(\alpha) +\|g_t^\Pi-g_t\|_{L^2(\rho_t;K_t)}^2.
\]
The refit starts from the finite-data estimate \(\widetilde\beta_t\) and adjusts \(\beta\) to reduce contraction violations while staying close to that estimate. The strength \(\alpha\) controls the balance between these two objectives. Since the projection error is independent of $\alpha$ and $\omega$, reducing $J_{t,\omega}(\alpha)$ also reduces the $J_t$ in \eqref{eq:kl_risk_interface_prelim}, thereby tightening the bound on the expected KL derivative. 

The score-induced transport velocity is $v_{\beta,t}(x) := u_t^\star(x)-K_t(x)\Phi_t(x)\beta.$ Its Euclidean contraction violation at rate \(\lambda>0\) is
\[
    c_\lambda(x,\beta) := \left[\lambda+\lambda_{\max}\!\left(\operatorname{sym}\nabla v_{\beta,t}(x)\right)\right]_+^2.
\]
For a fixed weight \(\omega_t:\mathbb R^d\to[0,1]\), independent of \(\zeta_t\), define $R^{\mathrm{hard}}_{t,\omega}(\beta):=\int \rho_t(x)\omega_t(x)c_\lambda(x,\beta)\,dx.$ Only the contraction penalty is weighted. We use a smooth convex \(C^2\) approximation \(R_{t,\omega}\) of \(R^{\mathrm{hard}}_{t,\omega}\) to enable the subsequent second-order analysis. Our objective is to retain contraction where it improves score estimation and relax it where it conflicts with accurate multimodal transport.

\section{Separator Obstruction}
For a multimodal target, no single component may dominate between modes. Several components can then have comparable posterior weights while their score vectors point toward different high-density regions, producing strong directional disagreement. For \(p_t^\star=\sum_k\pi_kp_{k,t}^\star\), define $\eta_k(x):=\frac{\pi_kp_{k,t}^\star(x)}{p_t^\star(x)}, \  s_k(x):=\nabla\log p_{k,t}^\star(x),\ \bar s(x):=\sum_k\eta_k(x)s_k(x).$\ Then define
\begin{equation}
\begin{aligned}
    \mathcal D_t(x):=\sum_k\eta_k(x)\bigl(s_k(x)-\bar s(x)\bigr)\bigl(s_k(x)-\bar s(x)\bigr)^\top .
\end{aligned}
\label{eq:modal_disagreement}
\end{equation}
as the posterior-weighted covariance of the component scores. 
The quantity $n^\top\mathcal{D}_t(x)n$ then measures posterior-weighted modal-score disagreement along a direction $n$. 

\begin{lemma}[Directional modal disagreement gives negative score slope]
\label{lem:modal_disagreement_score_slope}
Fix $x_0$, a unit direction $n$, and write
\[
    x(z)=x_0+zn,\quad g_t(z;n):=n^\top g_t(x(z)).
\]
Suppose that, for some $\kappa>0$ and every $z\in I_\ell=[-\ell,\ell]$,
\begin{equation}
\begin{aligned}
    n^\top\mathcal D_t(x(z))n&\ge n^\top\Bigl(\nabla^2\log\rho_t(x(z)) -\sum_k\eta_k(x(z))\nabla^2\log p_{k,t}^\star(x(z))\Bigr)n+\kappa . 
\end{aligned}
\label{eq:directional_disagreement_dominance}
\end{equation}
Then
\begin{equation}
    \partial_z g_t(z;n)\le-\kappa,\quad z\in I_\ell.
\label{eq:separator_negative_slope}
\end{equation}
\end{lemma}

See Appendix~\ref{app:proof_modal_score_slope} for the proof. This condition identifies a region between modes where nearby components pull the tracking correction in different directions. Near a separator, where several components have comparable posterior weight and pull toward different modes, $n^{\top}\mathcal{D}(x)n$ becomes large in the separator-normal direction. Because $\mathcal{D}_t$ enters $\nabla^2\log p_t^*$ positively, it enters the relative-score Jacobian $\nabla g_t$ negatively. Hence, strong modal disagreement drives the target-relative score to decrease across the separator. The next proposition shows when this disagreement outright conflicts with contraction.

\begin{proposition}[Negative score slope can conflict with contraction]
\label{prop:modal_disagreement_expansion}
Under the conditions of Lemma~\ref{lem:modal_disagreement_score_slope},
write \(v_g\) for the ideal feedback in
\eqref{eq:ideal_target_relative_feedback} with \(K_t=kI\), \(k>0\), and define
\begin{equation}
    r_t^\star(z;n):= n^\top\operatorname{sym}\nabla u_t^\star(x(z))n.
    \label{eq:reference}
\end{equation}
Then, for every \(z\in I_\ell\),
\begin{equation}
    \partial_z\bigl(n^\top v_g(x(z))\bigr)
    = r_t^\star(z;n)-k\partial_z g_t(z;n)
    \ge r_t^\star(z;n)+k\kappa .
    \label{eq:ideal_separator_expansion}
\end{equation}

By the Euclidean contraction condition in \eqref{eq:euclidean_contraction}, contraction at rate \(\lambda\) requires along the separator-normal direction \(n\), $n^\top \operatorname{sym}\nabla v_g(x(z))\,n     = \partial_z\bigl(n^\top v_g(x(z))\bigr) \le -\lambda .$
The ideal transport conflicts with Euclidean contraction whenever
\begin{equation}
    r_t^\star(z;n)+k\kappa+\lambda>0 . 
    \label{eq:separator_contraction_violation}
\end{equation}
\end{proposition}

See Appendix~\ref{app:proof_modal_expansion} for the proof. Essentially, this proposition formalizes the notion that the same score geometry that steers probability mass toward distinct modes can require local expansion across the separator. If the reference transport does not supply enough negative normal strain to offset this contribution, the ideal tracking velocity cannot also satisfy the prescribed contraction rate.

\begin{definition}[Active separator-normal tube]
\label{def:active_separator_tube}
Let \(n\) be a unit vector, \(I\subset\mathbb R\) a compact interval of positive length, and \(B\subset n^\perp\) a closed ball of positive radius. Set $\mathcal T_t:=\{zn+y:z\in I,\ y\in B\}.$ The tube is active with margin \(\kappa>0\) if \eqref{eq:directional_disagreement_dominance} holds at every \(x\in\mathcal T_t\), with \(x(z)\) replaced by \(x\). Define
\[
    \Delta_t(\mathcal T_t) := \inf_{x\in\mathcal T_t}\left\{n^\top\operatorname{sym}\nabla u_t^\star(x)n+k\kappa+\lambda\right\}.
\]
\end{definition}

The same directional calculation as in Lemmas~\ref{lem:modal_disagreement_score_slope} and Proposition \ref{prop:modal_disagreement_expansion} applies on every normal slice of \(\mathcal T_t\). Hence \(\Delta_t(\mathcal T_t)>0\) implies a contraction conflict throughout the tube. 
Let \(\mathfrak T_t\) be a finite collection of such tubes with \(\Delta_t(\mathcal T)>0\) and positive \(\rho_t\)-mass, and set \(\mathcal U_t:=\bigcup_{\mathcal T\in\mathfrak T_t}\mathcal T\).

\section{Local Score-Estimation Error Analysis}
The previous section established conditions under which the ideal tracking velocity conflicts with contraction near multimodal separators. Contraction penalties are nevertheless widely used to regularize learned dynamics and score-based models~\cite{singh2021learning,finlay2020train,gu2024lipschitz,tang2026contractive,abyaneh2026contractive}. We now study how the contraction penalty changes the expected score-estimation error \(J_{t,\omega}(\alpha)\). To analyze the score-estimation risk in \eqref{eq:coefficient_score_risk} locally, we approximate the contraction penalty around \(\beta_t^\star\) by
\begin{equation}
    R_{t,\omega}(\beta_t^\star+d) =R_{t,\omega}(\beta_t^\star) +a_{t,\omega}^\top d +\frac12 d^\top H_{t,\omega}d, \  H_{t,\omega}\succeq0.
    \label{eq:quadpen}
\end{equation}
Here \(a_{t,\omega}:=\nabla R_{t,\omega}(\beta_t^\star)\) and \(H_{t,\omega}:=\nabla^2R_{t,\omega}(\beta_t^\star)\).
\begin{proposition}[Local score-estimation error expansion]
\label{prop:local_risk_expansion}
Under the quadratic surrogate \eqref{eq:quadpen}, the
score-estimation error \eqref{eq:coefficient_score_risk} satisfies
\begin{align}
    &J_{t,\omega}(\alpha) = J_{t,\omega}(0)-2\Tr(H_{t,\omega}V_{\zeta,t})\alpha + \left[a_{t,\omega}^{\top}\Sigma_t^{-1}a_{t,\omega}+3\Tr\left(H_{t,\omega}\Sigma_t^{-1}H_{t,\omega}V_{\zeta,t}\right)\right]\alpha^2+O(\alpha^3).
\label{eq:riskexpansion}
\end{align}
\end{proposition}
This follows by substituting the local solution of \eqref{eq:statfit}
into \eqref{eq:coefficient_score_risk} and expanding at \(\alpha=0\).
For compactness, define
\begin{equation}
\begin{aligned}
    A_{t,\omega}&:=\Tr(H_{t,\omega}V_{\zeta,t}),\  B_{t,\omega}:=a_{t,\omega}^\top\Sigma_t^{-1}a_{t,\omega}\\
    C_{t,\omega}&:=3\Tr(H_{t,\omega}\Sigma_t^{-1}H_{t,\omega}V_{\zeta,t}), \ Q_{t,\omega}:=B_{t,\omega}+C_{t,\omega}.
\end{aligned}
\label{eq:AQ}
\end{equation}

Here, \(A_{t,\omega}\) governs the linear decrease in \(J_{t,\omega}\), \(B_{t,\omega}\) is the leading squared-bias term, and \(C_{t,\omega}\) is the noise-related quadratic term. Since the smoothed penalty \(R_{t,\omega}\) is convex and \(C^2\), its Hessian \(H_{t,\omega}=\nabla^2R_{t,\omega}(\beta_t^\star)\) is positive semidefinite. Together with \(V_{\zeta,t}\succeq0\), this gives $A_{t,\omega} \ge0.$ Moreover, since \(\Sigma_t\succ0\), $B_{t,\omega}  \ge0, \  C_{t,\omega} \ge0,$ and hence \(Q_{t,\omega}=B_{t,\omega}+C_{t,\omega}\ge0\). When \(Q_{t,\omega}>0\), the quadratic model has a unique minimizer over \(\alpha\ge0\)
\begin{equation}
    \alpha_{t,\omega}^{\mathrm{loc}} = \frac{A_{t,\omega}}{Q_{t,\omega}}, \quad \Delta J_{t,\omega}^{\mathrm{loc}} = \frac{A_{t,\omega}^2}{Q_{t,\omega}}.
    \label{eq:localvalue}
\end{equation}

The expansion gives a simple local rule. Contraction is more useful when \(A_{t,\omega}\) is large and \(Q_{t,\omega}\) is small. A large \(Q_{t,\omega}\)makes both the best penalty strength and the resulting improvement smaller. The next section shows that active separator-normal tubes can create a large \(Q_{t,\omega}\), and that masking these regions gives lower expected score-estimation error than applying contraction everywhere.

\section{Separator-Aware Masked Contraction}
We first study when a mask on \(\mathcal U_t\) improves score estimation over global contraction. For rollouts, we use pre-penalty velocity expansion to select where contraction is relaxed.

\begin{definition}[Separator-aware mask]
\label{def:separator_mask}
Using the theoretical separator set \(\mathcal U_t\) from Definition~\ref{def:active_separator_tube}, define
\[
    \omega_{\mathrm{sep},t}(x):=\mathbf 1_{\mathcal U_t^c}(x).
\]
Write \(R_{t,M}:=R_{t,\omega_{\mathrm{sep},t}}\), \(R_{t,G}:=R_{t,1}\), and similarly \(J_{t,M}:=J_{t,\omega_{\mathrm{sep},t}}\), \(J_{t,G}:=J_{t,1}\).
\end{definition}
To compare global and masked contraction, we additionally assume that, in a decoupled local model \(\beta=(\beta_o,s)\), spatial masking removes only the penalty on the separator-normal score slope \(s\), while retaining the penalty on \(\beta_o\).

\begin{assumption}[Decoupled separator block]
\label{ass:visible_separator_bias}
Let $\Sigma_t=\operatorname{diag}(\Sigma_o,\gamma_s),\ R_G=R_o+a_s(s-s^\star)+\tfrac12h_s(s-s^\star)^2,\  R_M=R_o,$ where \(\Sigma_o\succ0\), \(\gamma_s,h_s>0\), and \(a_s<0\). Define
\begin{equation}
    d_{\mathrm{eff}} :=-a_s/h_s =(\lambda+r_t^\star)/k-s^\star,\quad A_{\mathrm{sep}}:=h_sv_s,\quad B_{\mathrm{sep}} :=h_s^2d_{\mathrm{eff}}^2/\gamma_s,
    \label{eq:separator_effective_displacement}
\end{equation}
where \(v_s=\operatorname{Var}(\zeta_s)\). If \(A_o,Q_o\) are the retained-block terms from~\eqref{eq:AQ}, then
\begin{equation}
    A_M=A_o,\quad Q_M=Q_o,\quad A_G=A_o+A_{\mathrm{sep}},\quad Q_G=Q_o+B_{\mathrm{sep}} +\frac{3h_s^2v_s}{\gamma_s}.
    \label{eq:block_separator_AQ}
\end{equation}
\end{assumption}
This model separates the separator-normal score slope from the remaining coefficients. Masking gives up the separator's denoising contribution \(A_{\mathrm{sep}}\) while avoiding its bias cost \(B_{\mathrm{sep}}\).

\begin{proposition}[Separator-mask dominance]
\label{prop:visible_separator_mask_dominance}
Under Assumption~\ref{ass:visible_separator_bias}, suppose \(A_o,Q_o>0\). Within the second-order local approximation \eqref{eq:riskexpansion}, if \(B_{\mathrm{sep}}>A_G^2Q_o/A_o^2\), then
\[
    J_{t,M}(\alpha_M^{\mathrm{loc}}) < J_{t,G}(\alpha_G^{\mathrm{loc}}).
\]
If additionally \(A_o>A_{\mathrm{sep}}\), then, for sufficiently large \(B_{\mathrm{sep}}\), the block-refit risks satisfy
\[
    J_{t,M}(\alpha)<J_{t,G}(\alpha) \quad\text{for every }\alpha\ge\alpha_G^{\mathrm{loc}}.
\]
\end{proposition}
See Appendix~\ref{app:proof_separator_mask_dominance} for the proof. When the separator bias is large, avoiding that bias outweighs the denoising lost by masking. The masked method retains its advantage at separately optimized penalty strengths.

\begin{corollary}[Separator-strength scaling]
\label{cor:kappa_scaling}
Under Assumption~\ref{ass:visible_separator_bias}, suppose the projected score retains the separator-normal slope bound \(s^\star\le-\kappa\) and its reference strain satisfies \(r_t^\star+k\kappa+\lambda>0\). Then
\begin{equation}
    B_{\mathrm{sep}} \ge \frac{h_s^2}{\gamma_s} \left(\kappa+\frac{\lambda+r_t^\star}{k}\right)^2.
    \label{eq:strength}
\end{equation}
Holding \(r_t^\star\) and the other local coefficients fixed, \(\alpha_G^{\mathrm{loc}}\) and \(\Delta J_G^{\mathrm{loc}}\) admit \(O(\kappa^{-2})\) upper bounds.
\end{corollary}
See Appendix~\ref{app:proof_kappa_scaling} for the proof. As modal disagreement grows, the upper bound on the best local gain from global contraction shrinks. When contraction offers little estimation benefit at the separator, the dominance condition in Proposition~\ref{prop:visible_separator_mask_dominance} becomes easier to satisfy.

\paragraph*{Practical proxy.}
Definition~\ref{def:active_separator_tube} uses tubes to describe directional conflict over state-space regions, and \(\mathcal U_t\) collects the regions satisfying the conflict conditions. Constructing \(\mathcal U_t\) requires the modal decomposition, \(\nabla^2\log\rho_t\), and verification of \(\Delta_t(\mathcal T)>0\) on the tubes. These conditions generally cannot be verified in rollouts.

We therefore select locations in state space where contraction will be relaxed by ranking the pre-penalty velocity expansion  $\widehat D_{\mathrm{vel},t}(x):= \lambda_{\max}\!\left( \operatorname{sym}\nabla\widetilde v_t(x) \right), \  \widetilde v_t:=u_t^\star-K_t\widetilde g_t.$ For a prescribed relaxed mass \(m_t\), let \(\tau_t\) be the empirical \((1-m_t)\)-quantile of \(\widehat D_{\mathrm{vel},t}\), and define
\begin{equation}
    \widehat{\mathcal U}_t := \{x:\widehat D_{\mathrm{vel},t}(x)\ge\tau_t\}.
    \label{eq:practical_active_set}
\end{equation}
High velocity expansion provides a practical proxy for \(\mathcal U_t\) without requiring mode labels, but does not certify the conditions of Definition~\ref{def:active_separator_tube}. Appendix~\ref{app:pusht_detector} examines a task-aligned alternative for PushT. Relaxing contraction using this proxy may also allow unwanted within-mode expansion. Appendix~\ref{app:proof_within_mode_relaxation} addresses this concern through a conditional bound on tangential expansion in relaxed separator tubes.\

\section{Experiments}
\label{sec:experiments}
We evaluate when and where selective contraction improves multimodal distribution tracking. First, we examine how contraction penalization affects score-estimation error and validate the local theoretical prediction. Second, we study selective contraction in controlled settings with known target structure. Finally, we evaluate its practical applicability in learned-model settings where the evolving transported density \(\rho_t\) is not available in closed form. Since identifying the theoretical active-separator region requires the curvature of \(\rho_t\), modal information, and the reference-transport margin, we evaluate a velocity-expansion mask as a practical criterion for selective relaxation. Evaluation metrics and additional diagnostics are detailed in Appendices~\ref{app:detailed_experiments}--\ref{app:reproducibility}.

\subsection{Local Score-Estimation Error}
\begin{figure}[!h]
\centering
\includegraphics[width=.6\linewidth]{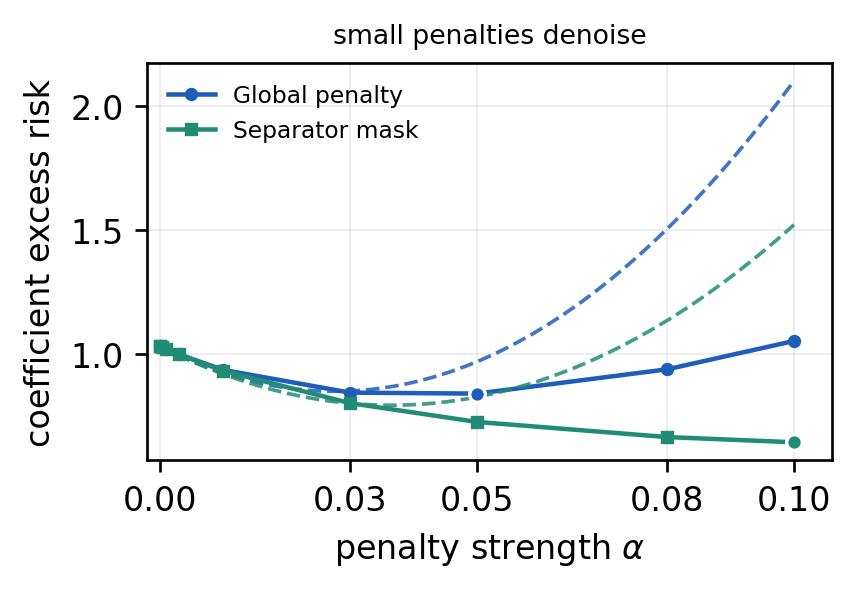}
\caption{Frozen-time score-estimation error for global and separator-aware contraction in a coefficient-noise simulation (\(N=1000\), 200 seeds). Solid curves show the measured error, and dashed curves show the local quadratic formula from \eqref{eq:riskexpansion}.}
\vspace{1em}
\label{fig:local_quadratic_calibration}
\end{figure}

We use a synthetic frozen-time experiment to examine whether the score-estimation benefit of separator masking suggested by the theory appears without imposing all the sufficient conditions used to prove mask dominance. Using the analytically specified current and target densities and reference field, we instantiate \(\mathcal U_t\) from Definition~\ref{def:active_separator_tube} as a fixed one-dimensional separator interval. With a degree-5 polynomial score, Fig.~\ref{fig:local_quadratic_calibration} shows that the local quadratic approximation matches the measured risk near \(\alpha=0\). The separator-aware mask achieves lower estimation error than global contraction at the evaluated positive penalty strengths.

\subsection{Oracle-to-Proxy Alignment}
\label{sec:oracle_proxy_alignment}

The frozen-time experiment in Fig.~\ref{fig:local_quadratic_calibration} used a fixed separator set \(\mathcal U_t\) constructed from known densities and showed lower measured score-estimation error than global penalization at the evaluated penalty strengths. Constructing this set in practical rollouts generally requires unavailable population-level quantities, including the curvature of the evolving current density and the target's modal structure. We therefore select relaxation regions by ranking pre-penalty velocity expansion.

To assess this proxy, we use a two-dimensional four-Gaussian target and a broad Gaussian current density, both specified analytically. The analytic reference mask in this audit is distinct from \(\mathcal U_t\): it selects the 15\% of current-state mass with the largest values of
\[
D_{\mathrm{ref},t}(x)=\lambda_{\max}(-\nabla g_t(x)).
\]
At the same relaxed mass, we compare this reference mask with masks ranked by exact and finite-sample pre-penalty velocity expansion over 120 paired seeds. We also add localized reference-field expansion away from the separators to examine expansion unrelated to modal separation.
\begin{table}[!t]
\centering
\caption{Overlap with the analytic reference mask at a common 15\% relaxed mass. Clean exact-velocity agreement holds by construction. Estimated results are means over 120 paired seeds.}
\vspace{1em}
\label{tab:main_oracle_proxy_alignment}
\footnotesize
\setlength{\tabcolsep}{4pt}
\begin{tabular}{@{}llcc@{}}
\toprule
Scenario & Expansion mask & Recall & Jaccard\\
\midrule
Clean & Exact velocity & 1.000 & 1.000\\
Clean & Estimated velocity & .812 & .687\\
Background expansion & Exact velocity & .945 & .895\\
Background expansion & Estimated velocity & .779 & .641\\
\bottomrule
\end{tabular}
\end{table}
In the clean setting, the reference and exact-velocity masks coincide by construction. The finite-sample detector recalls 81.2\% of the reference region. With expansion added away from the separators, recall is 94.5\% for the exact-velocity mask and 77.9\% for the estimated-velocity mask. These comparisons measure how estimation error and background expansion affect mask selection.
We next test whether the estimated-velocity mask retains the analytic reference mask's reduction in score-estimation error. Global contraction penalizes all states; the reference, estimated-velocity, and random masks each relax the same 15\% mass, selected by analytic separator-strength ranking, estimated velocity expansion, and random mask assignment, respectively.
\begin{table}[!t]
\centering
\caption{Score-estimation risk at \(\alpha=.1\) over 120 paired seeds; lower is better. Gain retained is the estimated-velocity mask's improvement over global contraction divided by the reference mask's improvement.}
\vspace{1em}
\label{tab:main_alignment_risk}
\scriptsize
\setlength{\tabcolsep}{3pt}
\begin{tabular}{@{}lccccc@{}}
\toprule
Scenario & Global \(\downarrow\) & Reference \(\downarrow\) & Estimated velocity \(\downarrow\) & Random \(\downarrow\) & Gain retained \(\uparrow\)\\
\midrule
Clean & .3160 & .1493 & .1567 & .2750 & 95.5\%\\
Background expansion & .3092 & .1481 & .1615 & .2698 & 91.7\%\\
\bottomrule
\end{tabular}
\end{table}
At \(\alpha=.1\), the estimated-velocity mask retains 95.5\% and 91.7\% of the reference mask's measured gain in the two scenarios (Table~\ref{tab:main_alignment_risk}). Its risk is lower than that of global contraction and same-mass random masking. In this controlled setting, the estimated-velocity mask preserves most of the reference mask's score-estimation benefit, supporting velocity expansion as a practical proxy for the separator-aware relaxation motivated by our analysis. The full penalty sweep appears in Appendix~\ref{app:oracle_proxy_alignment}. A separate fixed-\(\alpha\) sweep shows that the proxy's advantage over global contraction increases with the certified separator margin (Appendix~\ref{app:separator_margin_sweep}), consistent with the mechanism in Corollary~\ref{cor:kappa_scaling}.

\subsection{Learned-Model Experiments}
We evaluate selective contraction using Jacobians of learned velocity fields. In these experiments, the relaxation mask is constructed without using the evolving density, its derivatives, or modal information to identify separators. Swarm tracking and maze planning test its effectiveness in distribution tracking and multimodal trajectory generation.

\paragraph{Swarm tracking.}
We consider 500 stochastic agents tracking a moving 10-mode distribution. The velocity field is learned from finite samples, and contraction is relaxed on the 11\% of states with the largest estimated expansion.
\begin{table}[!t]
\centering
\caption{Swarm tracking over 10 seeds (mean $\pm$ SE; $\alpha=.04$, relaxed mass $m=.11$).}
\vspace{1em}
\label{tab:main_swarm}
\small
\setlength{\tabcolsep}{7pt}
\begin{tabular}{@{}lccc@{}}
\toprule
Method & Avg. SWD $\downarrow$ & Terminal SWD $\downarrow$ & CP decrease (\%) $\uparrow$\\
\midrule
No penalty & $.418\pm.012$ & $.515\pm.028$ & --\\
Global & $.422\pm.013$ & $.372\pm.055$ & $98.9$\\
Random mask & $.427\pm.030$ & $.438\pm.078$ & $99.0$\\
Expansion-based mask & $\mathbf{.381\pm.011}$ & $\mathbf{.261\pm.031}$ & $98.9$\\
\bottomrule
\end{tabular}
\end{table}
The Velocity-expansion mask achieves the lowest average and terminal SWD while matching the contraction-violation reduction of global contraction. Random masking does not provide comparable improvements.

\paragraph{Maze planning.}
To evaluate selective contraction in diffusion-based trajectory generation, we consider a goal-conditioned maze with two valid routes around a central obstacle. The penalty is applied to the reverse sampling velocity constructed from the denoising model. A frozen Vanilla diffusion model provides the velocity Jacobian, and contraction is relaxed on the 25\% most expanding states. We generate eight trajectories for each of 32 held-out start--goal conditions using 16 NFEs. Success requires collision-free goal reaching, while mode coverage is defined as $2\min(q_L,q_R)$, where $q_L$ and $q_R$ denote the fractions of successful trajectories following each route.
\begin{table}[!t]
\centering
\caption{Bimodal Maze over 10 seeds (mean $\pm$ 95\% confidence interval, relaxed mass $m=.25$).}
\vspace{1em}
\label{tab:main_diffusion}
\small
\setlength{\tabcolsep}{9pt}
\begin{tabular}{@{}lccc@{}}
\toprule
Method & Success (\%) $\uparrow$ & Coverage $\uparrow$ & CP decrease (\%) $\uparrow$\\
\midrule
Vanilla diffusion & $74.06\pm2.39$ & $.497\pm.025$ & --\\
CDP~\cite{abyaneh2026contractive} & $72.27\pm2.45$ & $.483\pm.019$ & $-10.8$\\
Global    & $67.58\pm3.44$ & $.448\pm.030$ & $\mathbf{25.2}$\\
Random mask       & $69.18\pm3.25$ & $.455\pm.027$ & $20.8$\\
Ours (Expansion-based mask) & $\mathbf{74.30\pm2.89}$ & $\mathbf{.498\pm.028}$ & $13.0$\\
\bottomrule
\end{tabular}
\end{table}
The velocity-expansion detector maintains Vanilla-level success and mode coverage while reducing contraction violations by 13.0\%. To assess task-level robustness beyond contraction-violation diagnostics, we add Gaussian perturbations to the diffusion state during sampling. Our method achieves the highest mean success at $\sigma=.25$ and $.4$ (Appendix~\ref{app:maze_results}).

\section{Limitations and Conclusion}

The proposed method targets a mixed regime in which contraction is beneficial over most of the state distribution but conflicts with accurate transport near mode-separating regions. It aims to recover tracking performance lost under global contraction while preserving the contraction penalty on the retained region. The theory isolates this mechanism through a frozen-time local refit under the stated finite-dimensional and smoothness assumptions. Equation~\eqref{eq:riskexpansion} characterizes the local behavior near \(\alpha=0\), while Proposition~\ref{prop:visible_separator_mask_dominance} and Corollary~\ref{cor:kappa_scaling} use a block-decoupled separator coordinate to identify when localized contraction bias dominates its denoising benefit. The oracle separator and practical velocity expansion detector remain distinct: reference-field strain, spatially varying or anisotropic gains, estimation noise, and weak separator margins can still produce false positives or missed regions. The analysis and experiments point to a common mechanism: near multimodal separators, contraction can penalize the expansion needed to track distinct modes and thereby bias score estimation. The controlled experiments expose this cost using a separator-aware mask; the alignment and learned-model experiments show that selective relaxation can remain effective when the relevant regions are inferred from an imperfect velocity field. Contraction should therefore be allocated spatially to retain its noise-reduction benefit without suppressing the expansion required to track distinct modes.

\clearpage
\appendix
\section{Detailed Experimental Results}
\label{app:detailed_experiments}

This appendix provides experimental details and additional results supporting Section~\ref{sec:experiments}. It first documents the frozen-time score-estimation calibration and compares an analytic separator-strength reference mask with masks based on exact and estimated velocity expansion. It then reports additional Gaussian, Duffing, swarm-tracking, and diffusion maze-planning results. Appendix~\ref{app:diffusion_routing} presents the reverse-flow formulation and the separate PushT evaluation.

\subsection{Evaluation Metrics and Comparison Protocol}
\label{app:evaluation_metrics}

\paragraph{Estimation and tracking error.}
The retained mass \(Z_\omega\) is the fraction of states on which a method applies its contraction penalty. When the true score is known, we report
\[
    J_{\mathrm{score}} :=\|\widehat g_{t,\alpha,\omega}-g_t\|_{L^2(\rho_t;K_t)}^2.
\]
For Gaussian and Duffing, the terminal KL ratio divides each method's terminal KL by the no-penalty terminal KL. For swarm, sliced Wasserstein distance (SWD) compares transported and target position--velocity samples through one-dimensional projections. Terminal SWD uses the final time, while Avg. SWD averages over evaluation times. Thus, ``Terminal KL or SWD'' denotes a KL ratio for Gaussian and Duffing and terminal SWD for swarm.

\paragraph{Diffusion task metrics.}
Maze success requires satisfying the collision, terminal, and kinodynamic checks. Its mode coverage measures successful
use of both routes, as defined in Appendix~\ref{app:maze_results}. In PushT, coverage is the fraction of the target region occupied by the final object footprint; success requires coverage of at least \(.95\), and trajectory SWD compares generated object-state trajectories with demonstrations.

\paragraph{Contraction diagnostics.}
We measure contraction violation on the states where the pre-penalty mask retains the penalty. For each task, all methods are evaluated on the same retained states.In Euclidean tracking, define
\[
    \mu_{M,t}(x) :=\lambda_{\max}\!\left(
    \operatorname{sym}\nabla v_{M,t}(x)\right), \quad
    c_{M,t}(x):=[\lambda+\mu_{M,t}(x)]_+^2.
\]
We also report \(\bar\mu_{\mathrm{ret}}(M)\), the mean of \(\mu_{M,t}(x)\) over these same retained states, evaluation times, and paired seeds. Smaller values indicate less local expansion on average.
Let \(C_M\) be the mean pointwise penalty for method \(M\), averaged over evaluation times and paired seeds. Let \(C_{\mathrm{base}}\) be the corresponding mean for no penalty in tracking tasks or Vanilla diffusion in diffusion tasks. We report
\[
    \text{CP decrease}(M) =100\left(1-\frac{C_M}{C_{\mathrm{base}}}\right)\%.
\]
A positive value means less average contraction violation on the retained states than the task baseline. Swarm computes \(\mu_{M,t}\) from its full position--velocity field; diffusion uses the time-normalized penalty in \eqref{eq:diffusion_penalty}.

\subsection{Frozen-Time Calibration and Score-Estimation Error}
\label{app:frozen_time}

\paragraph{Setup.}
We generate coefficient noise as $\widetilde\beta=\beta^\star+N^{-1/2}Lz$, where $z\sim\mathcal N(0,I)$ and $LL^\top=V_0$. We calibrate $V_0$ as 200 times the empirical coefficient covariance from 400 independent fits, each using 200 samples from $\mathcal N(0,1.8^2)$ with additive score-noise standard deviation $0.85$. The current distribution and target components are specified analytically, allowing us to identify a separator region where the ideal velocity conflicts with contraction and relax the penalty there. Figure~\ref{fig:local_quadratic_calibration} compares measured score-estimation error with the local quadratic prediction in \eqref{eq:riskexpansion}, using \(N=1000\) over 200 seeds. Table~\ref{tab:scorecert} reports a separate penalty-strength sweep over 30 seeds.

\paragraph{Results.}
We test whether the score-estimation benefit of separator masking appears in this polynomial refit without imposing or verifying all the sufficient conditions for mask dominance. The quadratic approximation tracks the measured risk near \(\alpha=0\), including the initial decrease in error. The separator-aware mask has lower error than global contraction at the positive penalty strengths shown in the calibration figure. In the separate sweep, both methods have lower mean error than the no-penalty baseline at \(\alpha=.03\). At \(\alpha=.30\), global contraction raises the mean error to \(6.06\), while the separator-aware mask lowers it to \(5.62\). At \(\alpha=1\), both exceed the baseline, but the masked error remains lower: \(6.26\) versus \(9.31\).

\begin{table}[!htbp]
\centering
\caption{Frozen-time penalty-strength sweep over 30 seeds. Values are mean $\pm$ SE, except CP decrease. Change denotes the difference in $J_{\mathrm{score}}$ relative to the no-penalty baseline.}
\vspace{1em}
\label{tab:scorecert}
\footnotesize
\setlength{\tabcolsep}{4pt}
\begin{tabular}{@{}llcccc@{}}
\toprule
Method & $\alpha$ & $J_{\mathrm{score}}$ $\downarrow$
& Change $\downarrow$ & $\bar\mu_{\mathrm{ret}}\downarrow$
& CP decrease $\uparrow$\\
\midrule
No penalty & 0 & $5.96\pm.29$ & $0.00\pm.00$
& $.01\pm.46$ & --\\
Global contraction & .03 & $5.77\pm.28$ & $-.18\pm.08$
& $-.20\pm.40$ & 13.5\%\\
Separator-aware & .03 & $5.75\pm.28$ & $-.20\pm.09$
& $-.26\pm.39$ & 19.0\%\\
Global contraction & .30 & $6.06\pm.29$ & $.10\pm.18$
& $-.52\pm.28$ & 44.0\%\\
Separator-aware & .30 & $5.62\pm.29$ & $-.33\pm.15$
& $-.80\pm.27$ & 45.1\%\\
Global contraction & 1.0 & $9.31\pm.33$ & $3.35\pm.24$
& $-.54\pm.23$ & 67.2\%\\
Separator-aware & 1.0 & $6.26\pm.32$ & $.30\pm.19$
& $-.96\pm.23$ & 59.5\%\\
\bottomrule
\end{tabular}
\end{table}

The two contraction diagnostics summarize different properties of the fitted field. At \(\alpha=1\), the separator-aware mask has a lower mean \(\bar\mu_{\mathrm{ret}}\) but a smaller CP decrease than global contraction. This difference is possible because \(\bar\mu_{\mathrm{ret}}\) averages the maximum local strain, whereas CP decrease is based on squared positive-part violations. Even so, the mask reduces contraction violations on the retained states by \(59.5\%\) and has substantially lower score-estimation error than global contraction. In this polynomial experiment, relaxing the penalty at the identified separator conflict improves score estimation while maintaining its effect on the retained region.

\subsection{Separator-Margin Sweep}
\label{app:separator_margin_sweep}

We fix $\rho_t=\mathcal N(0,1)$ and vary the mode separation $a$ in $p_t^\star=\frac12\mathcal N(-a,1)+\frac12\mathcal N(a,1)$ over $a\in\{1.2,1.6,2.0,2.4,2.8\}$. With $u_t^\star=0$, $K_t=I$, and $\lambda=.8$, the fixed interval $|x|\le .15$ has the analytically certified separator margin $\kappa=a^2\operatorname{sech}^2(.15a)$. We use degree-5 polynomial score refits with coefficient noise ($N=1000$, 80 paired seeds). The analytic separator, estimated pre-penalty velocity-expansion, and random masks each relax approximately $12.1\%$ of the current-state mass. 

\begin{figure}[!t]
\centering
\includegraphics[width=.68\linewidth]{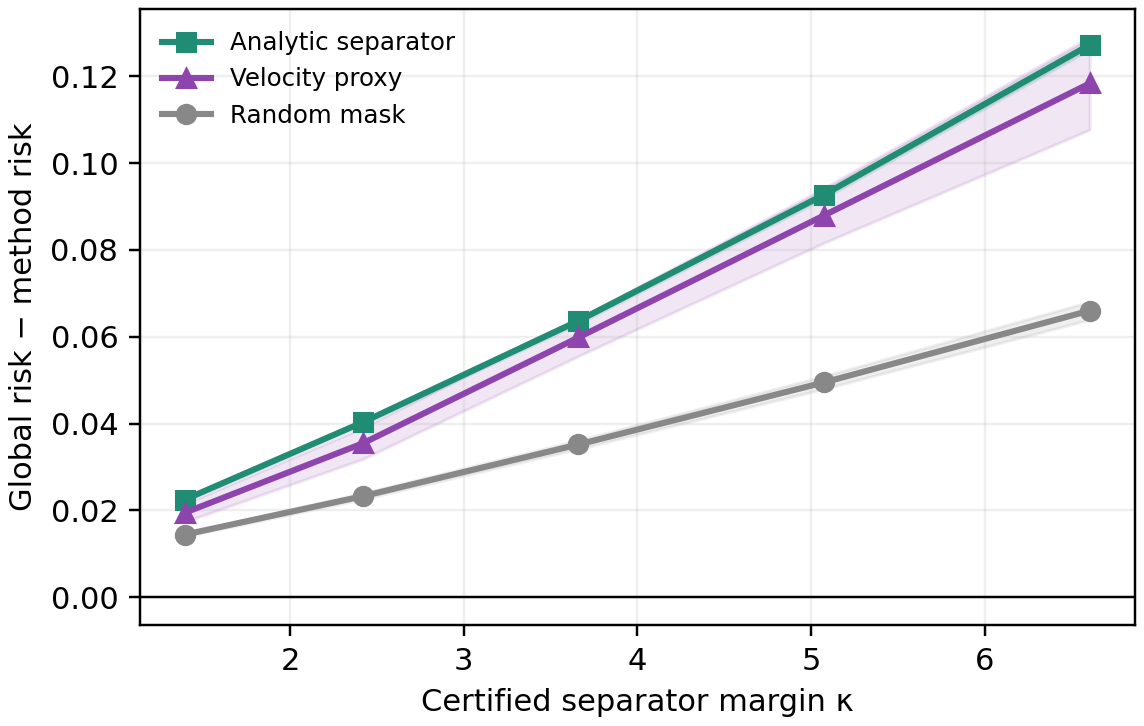}
\caption{Score-estimation risk difference relative to global contraction at a common penalty strength $\alpha=.1$. Shading shows pointwise 95\% confidence intervals for paired differences over 80 seeds. Positive values indicate lower risk than global contraction.}
\label{fig:separator_margin_sweep}
\end{figure}

At $\alpha=.1$, the estimated velocity mask's measured advantage over global contraction rises from $.0195$ at $\kappa=1.39$ to $.1183$ at $\kappa=6.60$ (Fig.~\ref{fig:separator_margin_sweep}). Its advantage increases across all five settings and remains above that of same-mass random masking. The finite-sample proxy therefore retains the growing separator-aware benefit observed with the analytic mask in this controlled sweep.

\subsection{Separator–Expansion Mask Alignment}
\label{app:oracle_proxy_alignment}

\paragraph{Setup.}
We use the equally weighted target $p_t^\star=\frac14\sum_{a,b\in\{-1,1\}} \mathcal N((1.8a,1.8b),0.8^2I)$ and current density $\rho_t=\mathcal N(0,2.25^2I)$. The finite-sample detector uses 300 current-state samples and target-parameter estimates based on 40 samples per component. In the clean setting, $K_t=I$ and $u_t^\star=0$, so the exact transport velocity is $v_g=-g_t$. From the known densities, we define the reference expansion score
\[
D_{\mathrm{ref},t}(x) :=\lambda_{\max}(-\nabla g_t(x)) =\lambda_{\max}\!\left( \nabla^2\log p_t^\star(x)-\nabla^2\log\rho_t(x) \right).
\]
The reference mask selects the 15\% of current-state mass with the largest positive scores; it does not use a fitted model. We compare it with masks selected by exact and finite-sample velocity expansion over 120 paired seeds. In a second setting, we add expansion away from the separators to the reference field while keeping the reference mask fixed. Recall is the fraction of reference-mask states selected by a velocity mask; Jaccard is the intersection divided by the union of the two masks.

\begin{figure}[!htbp]
\centering
\includegraphics[width=.90\linewidth]{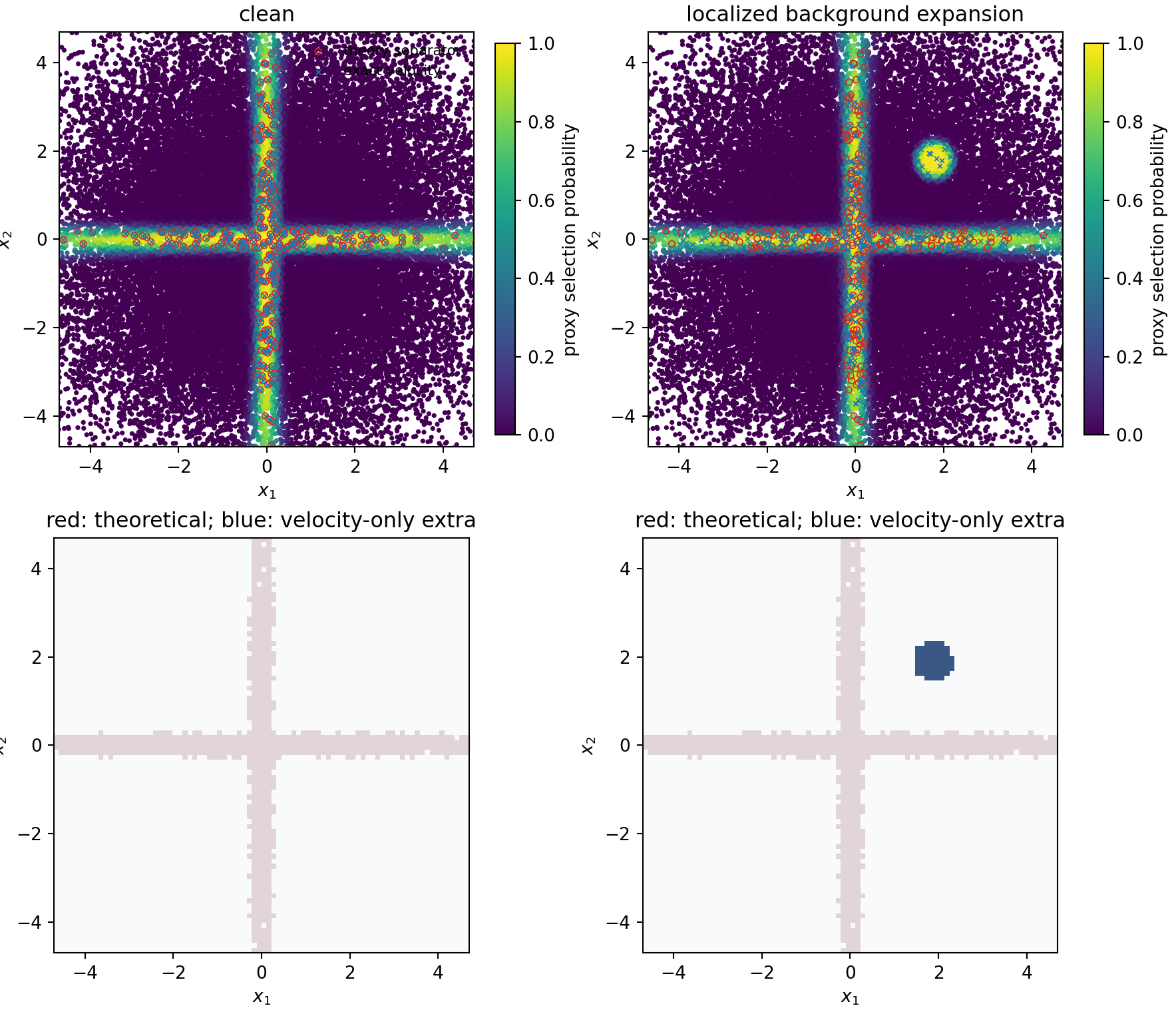}
\caption{Spatial alignment of the reference and expansion masks. In the upper panels, color shows how often the estimated-velocity mask selects each state; red circles mark the analytic reference mask and blue crosses mark the exact-velocity mask. The lower panels show states selected by the reference mask (red) and states selected only by velocity expansion (blue). Background expansion introduces selections away from the separators, while finite-sample estimation makes the selection boundary less sharp.}
\vspace{1em}
\label{fig:oracle_proxy_alignment}
\end{figure}

\paragraph{Alignment results.}
In the clean setting, $v_g=-g_t$, so exact velocity expansion equals $D_{\mathrm{ref},t}$ pointwise and the two masks coincide by construction (Table~\ref{tab:oracle_proxy_alignment} and Fig.~\ref{fig:oracle_proxy_alignment}). This clean agreement serves as a consistency check; the finite-sample and background-expansion comparisons assess robustness beyond this identity.  The estimated-velocity mask recalls 81.2\% of the reference region. With background expansion away from the separators, recall falls to 94.5\% for the exact-velocity mask and 77.9\% for the estimated-velocity mask. Background expansion and finite-sample estimation can therefore divert the expansion-based selection away from the reference region.
\begin{table}[!htbp]
\centering
\caption{Alignment with the analytic reference mask at a common 15\% relaxed mass. Estimated-velocity results are means over 120 paired seeds.}
\vspace{1em}
\label{tab:oracle_proxy_alignment}
\footnotesize
\setlength{\tabcolsep}{4pt}
\begin{tabular}{@{}llcc@{}}
\toprule
Scenario & Expansion mask & Recall & Jaccard\\
\midrule
Clean & Exact velocity & 1.000 & 1.000\\
Clean & Estimated velocity & .812 & .687\\
Background expansion & Exact velocity & .945 & .895\\
Background expansion & Estimated velocity & .779 & .641\\
\bottomrule
\end{tabular}
\end{table}

\begin{table}[!htbp]
\centering
\caption{Score-estimation risk over 120 paired seeds; lower is better. We report \(R_{\mathrm{gain}}\) only when the paired 95\% confidence interval for the reference mask's improvement over global contraction lies above zero.}
\vspace{1em}
\label{tab:alignment_score_risk}
\scriptsize
\setlength{\tabcolsep}{2.5pt}
\begin{tabular}{@{}llccccc@{}}
\toprule
Scenario & \(\alpha\) & \(J_{\mathrm{global}}\)
& \(J_{\mathrm{ref}}\) & \(J_{\mathrm{est}}\)
& \(\Delta J_{\mathrm{est}}\) & \(R_{\mathrm{gain}}\)\\
\midrule
Clean & .01 & .1468 & .1484 & .1484 & -.0017 & --\\
      & .03 & .1605 & .1475 & .1481 &  .0124 & 95.2\%\\
      & .10 & .3160 & .1493 & .1567 &  .1593 & 95.5\%\\
      & .30 & .9187 & .1865 & .2357 &  .6830 & 93.3\%\\
\midrule
Background expansion
      & .01 & .1467 & .1484 & .1487 & -.0020 & --\\
      & .03 & .1596 & .1474 & .1491 &  .0105 & --\\
      & .10 & .3092 & .1481 & .1615 &  .1477 & 91.7\%\\
      & .30 & .8890 & .1780 & .2547 &  .6343 & 89.2\%\\
\bottomrule
\end{tabular}
\end{table}

\paragraph{Score-estimation risk.}
We next examine whether the estimated-velocity mask retains the reference mask's score-estimation benefit. In the same four-Gaussian setting, we refit the frozen-time score using global contraction, the analytic reference mask, or the estimated-velocity mask, with a common 15\% relaxed mass for both masks. We sweep \(\alpha\in\{0.01,0.03,0.1,0.3\}\) and evaluate
\(J_M=\mathbb E_{\rho}[\|\widehat g_M-g^\star\|_2^2]\)
on independent states over 120 paired seeds. Define
\[
    \Delta J_{\mathrm{est}}
    :=J_{\mathrm{global}}-J_{\mathrm{est}},
    \qquad
    R_{\mathrm{gain}}
    :=\frac{J_{\mathrm{global}}-J_{\mathrm{est}}}
            {J_{\mathrm{global}}-J_{\mathrm{ref}}}.
\]
The no-penalty risk is .1491 in both scenarios. At \(\alpha=.01\), global contraction has slightly lower mean risk. As \(\alpha\) increases, global-contraction risk rises much more than the risks under the two masks. At \(\alpha=.1\), the paired 95\% confidence intervals for \(\Delta J_{\mathrm{est}}\) are \([.1352,.1834]\) in the clean setting and \([.1251,.1702]\) with background expansion. The estimated-velocity mask retains 95.5\% and 91.7\% of the reference mask's respective gains. A same-mass random mask has higher risks, .2750 and .2698, showing that the selected locations matter. In this controlled setting, the estimated-velocity mask preserves most of the reference mask's score-estimation benefit. This supports velocity expansion as a practical proxy for the separator-aware relaxation motivated by our analysis.

\subsection{Gaussian End-to-End Rollout}
\label{app:gaussian_rollout}

\paragraph{Setup.}
The fitted target-relative score defines the transport velocity in a Gaussian-mixture tracking problem. We compare no penalty, global contraction, a same-mass random mask, and the velocity-Expansion-based mask over 10 seeds. Penalized methods use \(\alpha=2\); both masks prescribe relaxed mass \(m=.11\).

\begin{table}[!htbp]
\centering
\caption{Gaussian rollout over 10 seeds (mean $\pm$ SE). Penalized rows use \(\alpha=2\); the velocity-expansion and random masks relax matched mass \(m=.11\).}
\vspace{1em}
\label{tab:separator}
\footnotesize
\setlength{\tabcolsep}{5pt}
\begin{tabular}{@{}lcccc@{}}
\toprule
Method & KL ratio $\downarrow$
& $\bar\mu_{\mathrm{ret}}\downarrow$
& CP decrease $\uparrow$
& $Z_\omega$\\
\midrule
No penalty
& $1.000\pm.000$ & $.120\pm.003$ & -- & 1.00\\
Global contraction
& $.615\pm.029$ & $.101\pm.004$ & 7.1\% & 1.00\\
Same-mass random
& $.619\pm.043$ & $.100\pm.004$ & 7.2\% & .89\\
Expansion-based mask
& $.391\pm.010$ & $.035\pm.002$ & 28.9\% & .89\\
\bottomrule
\end{tabular}
\end{table}

\paragraph{Results.}
Table~\ref{tab:separator} shows that the Expansion-based mask reduces the mean terminal KL ratio from \(.615\) under global contraction to \(.391\), while increasing retained CP decrease from \(7.1\%\) to \(28.9\%\). The same-mass random mask remains close to global contraction. This comparison supports the importance of the location at which contraction is relaxed.

\paragraph{Sensitivity to relaxed mass.}
Table~\ref{tab:mask_mass_sensitivity} varies only the prescribed velocity-expansion detector's mass at fixed \(\alpha=2\), using the same 10 seeds. The velocity-expansion detector has a lower mean KL ratio than global contraction at every tested mass, \(m\in\{.05,.10,.15,.25\}\). The benefit is therefore not confined to the default \(m=.11\), although it decreases at the larger tested masses.

\begin{table}[!htbp]
\centering
\caption{Gaussian prescribed-mass sensitivity at fixed \(\alpha=2\) over the same 10 seeds. KL ratios are mean \(\pm\) SE relative to the no-penalty rollout; no hyperparameter other than the relaxed velocity-expansion detector's mass is changed.}
\vspace{1em}
\label{tab:mask_mass_sensitivity}
\small
\begin{tabular}{@{}ccc@{}}
\toprule
Relaxed mass \(m\) & KL ratio \(\downarrow\) & Retained mass \(Z_\omega\)\\
\midrule
.05 & $.395\pm.014$ & .95\\
.10 & $.396\pm.013$ & .90\\
.15 & $.416\pm.012$ & .85\\
.25 & $.466\pm.011$ & .75\\
\bottomrule
\end{tabular}
\end{table}

\subsection{Duffing Nonlinear Rollout}
\label{app:duffing_rollout}

\paragraph{Setup.}
The Duffing rollout tests nonlinear distribution tracking beyond the Gaussian setting. We compare no penalty, global contraction, and the velocity-expansion-based mask over 10 seeds. We set the contraction-penalty weight in the score refit \eqref{eq:statfit} to \(\alpha=2\) for the penalized methods. The velocity-expansion detector prescribes relaxed mass \(m=.11\). KL ratios are computed from each method's rollout. Contraction diagnostics are evaluated on common states from the no-penalty rollout and the shared retained region.

\begin{table}[!htbp]
\centering
\caption{Duffing rollout over 10 seeds (mean $\pm$ SE, except CP decrease). Penalized rows use \(\alpha=2\). The velocity-expansion detector relaxes mass \(m=.11\). KL ratios use each method's rollout; contraction diagnostics use common no-penalty states and the shared retained region.}
\vspace{1em}
\label{tab:duffing}
\footnotesize
\setlength{\tabcolsep}{2.4pt}
\begin{tabular}{@{}lcccc@{}}
\toprule
Method & KL ratio $\downarrow$
& $\bar\mu_{\mathrm{ret}}\downarrow$
& CP decrease $\uparrow$
& $Z_\omega$\\
\midrule
No penalty
& $1.000\pm.000$ & $.097\pm.009$ & -- & 1.00\\
Global contraction
& $.978\pm.002$ & $.083\pm.010$ & 5.1\% & 1.00\\
Expansion-based mask
& $.958\pm.005$ & $.014\pm.005$ & 25.5\% & .89\\
\bottomrule
\end{tabular}
\end{table}

\paragraph{Results.}
Global contraction modestly lowers the mean terminal KL ratio relative to no penalty (Table~\ref{tab:duffing}). The expansion-based mask has the lowest mean KL ratio, \(.958\), and the lowest retained mean Euclidean expansion, \(.014\). It also gives the largest decrease in the retained contraction-violation penalty, \(25.5\%\). These results indicate improved tracking and reduced mean local expansion on the evaluated region. The positive value of \(\bar\mu_{\mathrm{ret}}\) does not establish uniform contraction.

\subsection{Learned Stochastic Swarm Tracking}
\label{app:swarm_tracking}

\paragraph{Setup.}
We simulate \(500\) second-order stochastic agents with state \(x_i=(p_i,v_i)\in\R^4\) and dynamics
\[
    dp_i=v_i\,dt,\qquad dv_i=u_i\,dt+\sigma\,dW_i.
\]
The moving 10-mode target undergoes splitting, obstacle routing, a close encounter between oppositely moving subgroups, and reformation. At each update, a potential \(f_\theta:\R^4\to\R\) is fitted by logistic classification of current and target samples using an MLP with three hidden layers of 128 tanh units. Its learned score determines the acceleration, and contraction is penalized on the full phase-space field. Joint position--velocity SWD averages one-dimensional Wasserstein distances over random projections, avoiding density estimation. Penalized methods use \(\alpha=.04\), and the velocity-expansion detector and random masks prescribe relaxed mass \(m=.11\).

\begin{table}[!htbp]
\centering
\caption{Learned second-order stochastic swarm tracking over 10 seeds (mean $\pm$ SE). Penalized methods use \(\alpha=.04\); the velocity-expansion detector and random masks relax matched mass \(m=.11\).}
\vspace{1em}
\label{tab:swarm}
\footnotesize
\setlength{\tabcolsep}{.5pt}
\begin{tabular}{@{}lccccc@{}}
\toprule
Method
& Avg. SWD $\downarrow$
& Terminal SWD $\downarrow$
& $\bar\mu_{\mathrm{ret}}\downarrow$
& CP decrease $\uparrow$
& $Z_\omega$\\
\midrule
No penalty
& $.418\pm.012$ & $.515\pm.028$
& $2.927\pm.345$ & -- & 1.00\\
Global contraction
& $.422\pm.013$ & $.372\pm.055$
& $0.262\pm.015$ & 98.9\% & 1.00\\
Same-mass random
& $.427\pm.030$ & $.438\pm.078$
& $0.276\pm.016$ & 99.0\% & .89\\
Expansion-based mask
& $\mathbf{.381\pm.011}$ & $\mathbf{.261\pm.031}$
& $0.290\pm.014$ & 98.9\% & .89\\
\bottomrule
\end{tabular}
\end{table}

\paragraph{Results.}
All penalized methods reduce contraction violations and improve terminal SWD relative to no penalty (Table~\ref{tab:swarm}). Global contraction and random masking, however, do not improve time-averaged SWD. The Expansion-based mask improves both average and terminal SWD while retaining a \(98.9\%\) CP decrease, equal to the reported global value.

\subsection{Diffusion Obstacle Routing}
\label{app:maze_results}

\begin{figure}[!htbp]
\centering
\includegraphics[width=.62\linewidth]{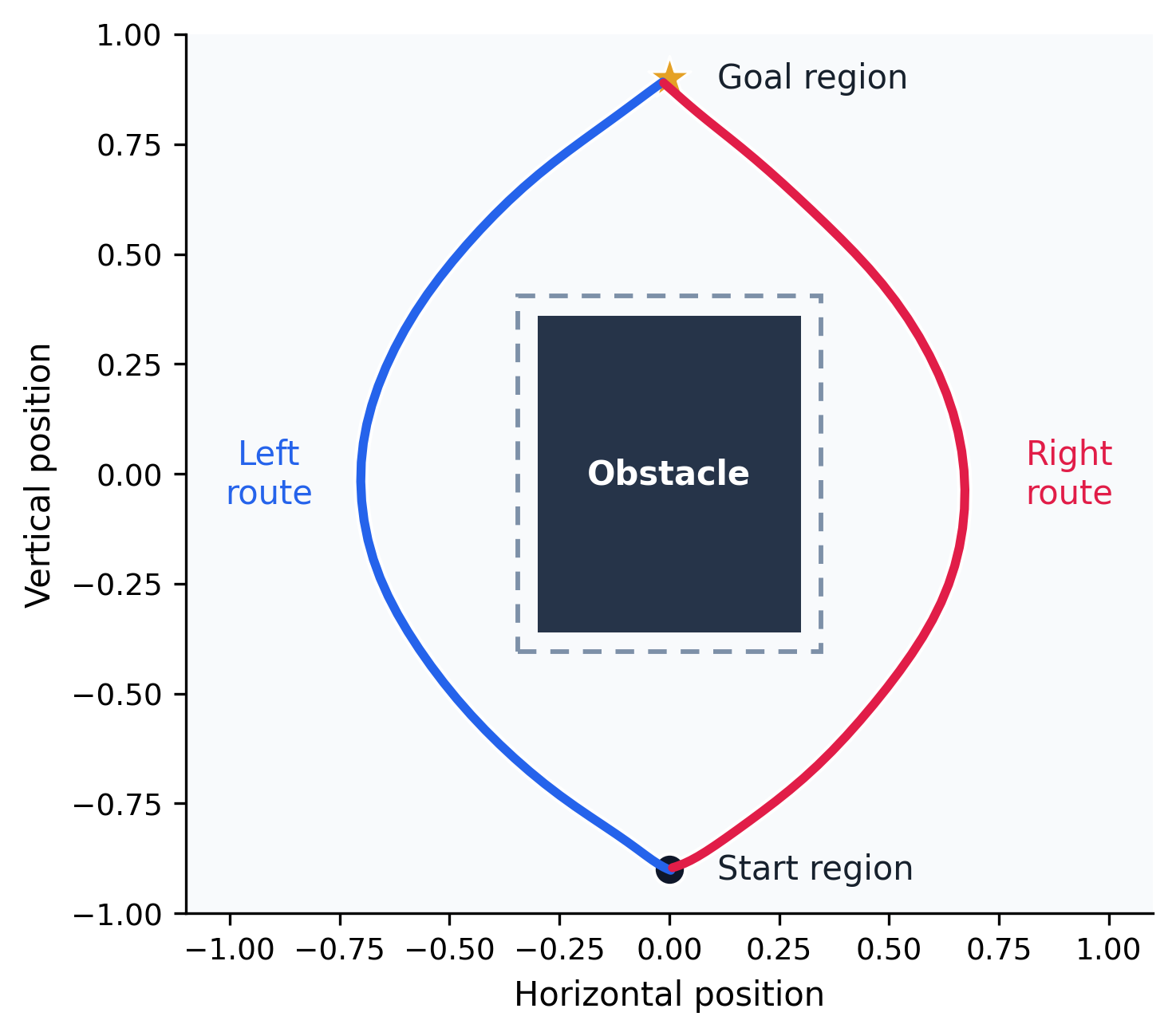}
\caption{Obstacle-routing environment and two feasible training demonstrations. The blue and red trajectories pass to the left and right of the obstacle from nearly identical start--goal conditions. The dashed outline marks the collision boundary}
\label{fig:maze_environment}
\end{figure}

\paragraph{Setup.}
We study goal-conditioned navigation with two-dimensional double-integrator dynamics, \(\dot p=v\) and \(\dot v=u\). A central obstacle creates two feasible route modes for nearly identical start--goal conditions. Figure~\ref{fig:maze_environment} shows one collision-free training demonstration for each mode.

A variance-preserving diffusion model generates 16 Fourier coefficients, eight for each acceleration axis, which are decoded into a complete trajectory. Its goal-conditioned noise predictor is a residual MLP with three blocks of width 192. Each seed uses 200 training demonstrations.

Vanilla diffusion uses denoising alone. CDP~\cite{abyaneh2026contractive} applies a denoiser-Jacobian penalty globally. Global reverse, random masking, and our method instead use the same reverse-velocity contraction penalty, penalty strength, and base initialization. Global reverse penalizes all noisy states. Random masking excludes 25\% uniformly, whereas our method excludes the 25\% with the largest reverse-field expansion measured by a frozen Vanilla detector.

We evaluate all methods over 10 paired seeds using deterministic 16-NFE sampling. For each seed, we generate eight trajectories for each of 32 held-out start--goal conditions. Success requires a collision-free trajectory satisfying the terminal and kinodynamic constraints. Valid-mode coverage is the mean across conditions of \(2\min(q_L,q_R)\), where \(q_L\) and \(q_R\) are the fractions of successful trajectories using the left and right routes.

\begin{table}[!htbp]
\centering
\caption{Diffusion obstacle routing at 16 NFEs (means over 10 seeds). CP decrease is relative to Vanilla on the same states retained by the frozen Vanilla detector. \(Z_\omega\) is the fraction of training states receiving the contraction penalty.}
\vspace{1em}
\label{tab:diffusion_routing}
\footnotesize
\setlength{\tabcolsep}{1.5pt}
\begin{tabular}{@{}lccccc@{}}
\toprule
Method
& \shortstack{Success (\%) $\uparrow$}
& \shortstack{Mode coverage $\uparrow$}
& $\bar\mu_{\mathrm{ret}}\downarrow$
& \shortstack{CP decrease (\%) $\uparrow$}
& $Z_\omega$\\
\midrule
Vanilla diffusion & 74.06 & .497 & -.415 & -- & 1.00\\
CDP               & 72.27 & .483 & -.394 & -10.8 & 1.00\\
Global reverse    & 67.58 & .448 & -.410 & \(\mathbf{25.2}\) & 1.00\\
Random mask       & 69.18 & .455 & -.413 & 20.8 & .75\\
Ours              & \(\mathbf{74.30}\) & \(\mathbf{.498}\)
                  & \(\mathbf{-.429}\) & 13.0 & .75\\
\bottomrule
\end{tabular}
\end{table}

\paragraph{Results.}
Global reverse achieves the largest retained-region CP decrease, \(25.2\%\), but its mean success and mode coverage fall to \(67.58\%\) and \(.448\). Random masking improves these outcomes to \(69.18\%\) and \(.455\), yet remains below our method despite relaxing the same 25\% mass. Our method reaches \(74.30\%\) success and \(.498\) coverage while retaining a \(13.0\%\) CP decrease. Its paired success advantages are \(6.72\) percentage points over Global reverse  and \(5.12\) points over Random mask. Thus, the comparison with Global reverse tests selective relaxation under the same contraction penalty, and the comparison with Random mask shows that the selected locations matter.

\paragraph{Sampling perturbations.}
We add $\varepsilon\sim\mathcal N(0,\sigma^2I)$ to the normalized diffusion state once after the ninth update of deterministic 16-NFE sampling. Within each seed, methods share the held-out conditions, initial noise, and perturbation draw.

\begin{table}[!htbp]
\centering
\caption{Maze success under sampling perturbations (percent; mean $\pm$ 95\% confidence interval over 10 paired seeds).}
\vspace{1em}
\label{tab:maze_perturbation}
\footnotesize
\setlength{\tabcolsep}{3pt}
\begin{tabular}{@{}lcccc@{}}
\toprule
Method & $\sigma=0$ & $\sigma=.1$ & $\sigma=.25$ & $\sigma=.4$\\
\midrule
Vanilla diffusion & $74.1\pm2.4$ & $73.1\pm2.8$ & $69.1\pm3.3$ & $60.7\pm4.6$\\
CDP & $72.3\pm2.5$ & $71.8\pm2.3$ & $67.6\pm3.0$ & $59.6\pm3.6$\\
Global reverse & $67.6\pm3.4$ & $67.7\pm3.8$ & $65.2\pm3.8$ & $57.7\pm4.5$\\
Random mask & $69.2\pm3.3$ & $68.7\pm3.6$ & $65.7\pm3.6$ & $58.3\pm4.7$\\
Ours & $74.3\pm2.9$ & $73.0\pm3.1$ & $69.7\pm3.7$ & $62.0\pm4.7$\\
\bottomrule
\end{tabular}
\end{table}

Our method achieves the highest mean success at $\sigma=.25$ and $.4$ ($69.7\%$ and $62.0\%$, respectively), showing favorable task performance under the tested sampling perturbations. This suggests that the benefit of selecting where contraction is relaxed persists when sampling is perturbed.

\section{Diffusion Control: Reverse-Flow Formulation and PushT~Evaluation}
\label{app:diffusion_routing}
\label{app:reproducibility}
This appendix expresses reverse diffusion as a probability-flow ODE and uses the Jacobian of its velocity field to define a contraction penalty and a frozen-model expansion detector. 

Let \(z\) denote the generated trajectory representation, \(c\) the task condition, and \(\epsilon_\theta(z,t,c)\) the learned noise predictor. For the reverse sampling clock \(\tau=1-t\), the probability-flow ODE has density \(q_{\theta,\tau}\) and velocity

\begin{equation}
    \partial_\tau q_{\theta,\tau} + \nabla_z\cdot \bigl(q_{\theta,\tau}v_{\theta,\tau}\bigr)=0, \quad v_{\theta,\tau}(z,c) = \frac{\beta(t)}{2} \left(z-\frac{\epsilon_\theta(z,t,c)}{\sigma(t)}\right).
    \label{eq:diffusion_probability_flow}
\end{equation}
Here \(\beta(t)\) is the diffusion rate and \(\sigma(t)\) the noise standard deviation. Differentiation with respect to \(z\) gives

\begin{equation}
    J_{\theta,\tau}(z,c) = \frac{\beta(t)}{2}I - \frac{\beta(t)}{2\sigma(t)}\nabla_z\epsilon_\theta(z,t,c).
    \label{eq:diffusion_reverse_jacobian}
\end{equation}
Define the per-sample reverse-field contraction loss
\begin{equation}
    \ell^{\mathrm{ctr}}_{\theta,t}(z,c) = \frac{\left[\lambda+\lambda_{\max}\bigl(\operatorname{sym}J_{\theta,\tau}(z,c)\bigr) \right]_+^2 }{\beta(t)^2}, \quad \lambda=0.05.
    \label{eq:diffusion_penalty}
\end{equation}
The factor \(\beta(t)^{-2}\) normalizes the loss across diffusion times without changing where it vanishes. A frozen Vanilla model \(\bar\theta\) defines the pre-penalty expansion score
\begin{equation}
    \widehat D_{\mathrm{vel},t}(z,c) = \lambda_{\max} \left(\operatorname{sym}J_{\bar\theta,\tau}(z,c)\right).
    \label{eq:maze_velocity_detector}
\end{equation}

At each sampled diffusion time, the frozen detector ranks the noisy states in the contraction minibatch. For a prescribed relaxed fraction \(m_t\), let \(\widehat\omega_{\bar\theta,t}(z,c)\) be zero on the highest-ranked \(m_t\) fraction and one elsewhere. The selective refit minimizes
\begin{equation}
    \mathcal L(\theta) = \mathcal L_{\mathrm{DSM}}(\theta) + \gamma\,\mathbb E_{t,z,c}\! \left[\widehat\omega_{\bar\theta,t}(z,c)\ell^{\mathrm{ctr}}_{\theta,t}(z,c)\right], \quad \gamma>0.
    \label{eq:diffusion_selective_objective}
\end{equation}
Here \(\mathcal L_{\mathrm{DSM}}\) denotes the denoising score-matching loss, which is evaluated on all training samples. The detector computed from the model determines where the contraction penalty is omitted.

\subsection{PushT: Task and Evaluation Protocol}
\label{app:pusht}
\label{sec:pusht}

Given the initial pusher--object state and target pose, the diffusion policy generates 12 two-dimensional pusher waypoints. These are decoded into 60 commands and executed open-loop. Training uses 80 demonstrations: two successful, opposite-side contact strategies for each of 40 conditions. Both strategies rotate the object toward the same target. Their demonstrated endpoint actions achieve mean target coverage of \(.965\), whereas their pointwise midpoint fails all 40 conditions, with mean coverage of \(.905\).

For each of 10 held-out seeds, we sample eight trajectories for each of 32 initial conditions at 8 NFEs. We measure final-object coverage as
\begin{equation}
    \operatorname{Cov}(B_H,G) =\frac{\operatorname{area}(B_H\cap G)}{\operatorname{area}(G)},
    \label{eq:pusht_coverage}
\end{equation}
where \(B_H\) is the final object footprint and \(G\) the target region; success requires coverage of at least \(.95\). Trajectory SWD compares generated object-state trajectories with demonstrations.

\subsection{PushT: Contact-Mode Detector}
\label{app:pusht_detector}

The velocity-based detector ranks noisy states by the largest local expansion of the reverse diffusion field. A high score indicates a conflict with contraction, but does not establish that the expansion separates the final trajectory modes. In PushT, the 24 waypoint coordinates describe the pusher's entire trajectory, whereas the two contact strategies differ primarily in the side from which the pusher initially approaches the object. The largest expansion may therefore reflect changes in later waypoints or variations within one approach strategy, rather than a shift between the two contact sides.

For PushT, we instead use a task-specific detector based on the two approach sides represented in the training demonstrations. It ranks each noisy state by the proximity of its predicted clean trajectory to the boundary between these contact modes. A frozen Vanilla model predicts a clean pusher trajectory \(\widehat x_{0,\bar\theta}(z,t,c)\) from a noisy trajectory \(z\). Let \(\widehat p_j\) be its \(j\)-th predicted waypoint, \(b_0(c)\) the initial object center, and \(e_\perp(c)\) the lateral direction defined by the goal pose. We summarize the early approach by 

\begin{equation}
    a(\widehat x_{0,\bar\theta},c) = \frac{1}{3}\sum_{j=1}^{3}e_\perp(c)^\top\bigl(\widehat p_j-b_0(c)\bigr).
    \label{eq:pusht_approach_coordinate}
\end{equation}
Let \(a_0\) be the midpoint of the two contact-mode centers measured from the training demonstrations. The sign of \(a-a_0\) indicates the predicted approach side relative to this midpoint. We define the soft assignment
\begin{equation}
    \pi_{\bar\theta}(z,t,c) = \operatorname{sigmoid} \left(\frac{a(\widehat x_{0,\bar\theta}(z,t,c),c)-a_0}{T}\right),
    \label{eq:pusht_soft_mode_assignment}
\end{equation}
where \(T>0\) controls its softness and absorbs the scale of the approach coordinate. The detector is the normalized binary entropy of this assignment:
\begin{equation}
    \widehat D_{\mathrm{ent},t}(z,c) = -\frac{\pi_{\bar\theta}\log\pi_{\bar\theta}+(1-\pi_{\bar\theta})\log(1-\pi_{\bar\theta})}{\log 2}.
    \label{eq:pusht_contact_detector}
\end{equation}
We relax contraction on the highest-scoring states, whose predicted early approaches lie closest to the midpoint between the demonstrated contact sides. The contraction loss itself is unchanged. The detector uses the frozen model and training demonstrations, without held-out success labels; it relies on specified contact modes rather than discovering unknown ones.

\subsection{PushT: Results and Interpretation}
\label{app:pusht_results}

\begin{table}[!htbp]
\centering
\caption{Open-loop PushT at 8 NFEs over 10 held-out seeds (mean $\pm$ 95\% $t$ confidence interval). The mode-entropy mask relaxes the highest-ranked 25\% of states. The dagger denotes a paired improvement over CDP whose 95\% interval excludes zero.}
\vspace{1em}
\label{tab:pusht}
\label{tab:pusht_appendix}
\small
\setlength{\tabcolsep}{6pt}
\begin{tabular}{@{}lccc@{}}
\toprule
Method & Success (\%) $\uparrow$ & Coverage $\uparrow$ &
Trajectory SWD $\downarrow$\\
\midrule
Vanilla diffusion & $41.84\pm2.79$ & $.9186\pm.0067$ &$.0144\pm.0015$\\
CDP & $41.25\pm2.42$ & $.9161\pm.0091$ & $.0141\pm.0018$\\
Mode-entropy mask & $\mathbf{41.91\pm2.24}$ & $\mathbf{.9194\pm.0087}^{\dagger}$ & $\mathbf{.0139\pm.0014}$\\
\bottomrule
\end{tabular}
\par\medskip
\begin{tabular}{@{}lcccc@{}}
\toprule
Method & $\bar\mu\downarrow$ & $\bar\mu_{\mathrm{ret}}\downarrow$ &
CP decrease (\%) $\uparrow$ & $Z_\omega$\\
\midrule
Vanilla diffusion & $4.9212\pm.0121$ & $4.9160\pm.0140$ & -- & $1.00$\\
CDP & $\mathbf{4.7923\pm.0769}$ & $\mathbf{4.7796\pm.0850}$ & $\mathbf{14.17\pm5.16}$ & $1.00$\\
Mode-entropy mask & $4.8069\pm.0774$ & $4.7946\pm.0838$ & $13.06\pm5.46$ & $.75$\\
\bottomrule
\end{tabular}
\end{table}

At 8 NFEs, the task-specific mode-entropy mask achieves task-performance means close to those of Vanilla diffusion while reducing measured contraction violation on the shared retained region by \(13.06\%\). The contraction penalty remains active on \(75\%\) of sampled states. This supplementary result illustrates the applicability of selective relaxation using a contact-mode detector.

\section{Proofs}

\subsection{Lemma~\ref{lem:modal_disagreement_score_slope}}
\label{app:proof_modal_score_slope}
\begin{proof}
By the mixture Hessian identity,
\[
    \nabla^2\log p_t^\star = \sum_k\eta_k\nabla^2\log p_{k,t}^\star+\mathcal D_t.
\]
Along \(x(z)=x_0+zn\),
\[
    \partial_z g_t(z;n) = n^\top\!\left(\nabla^2\log\rho_t-\nabla^2\log p_t^\star\right)n.
\]
Substitution yields
\[
    \partial_z g_t(z;n) = n^\top\!\left( \nabla^2\log\rho_t -\sum_k\eta_k\nabla^2\log p_{k,t}^\star \right)n -n^\top\mathcal D_t n,
\]
with all quantities evaluated at \(x(z)\). Condition~\eqref{eq:directional_disagreement_dominance} gives~\eqref{eq:separator_negative_slope}.
\end{proof}

\subsection{Proposition~\ref{prop:modal_disagreement_expansion}}
\label{app:proof_modal_expansion}
\begin{proof}
Applying~\eqref{eq:separator_negative_slope} to \(v_g=u_t^\star-kg_t\) gives \eqref{eq:ideal_separator_expansion}. If \(r_t^\star(z;n)+k\kappa+\lambda>0\), its normal derivative exceeds \(-\lambda\), contradicting the necessary normal-direction condition in~\eqref{eq:euclidean_contraction}.
\end{proof}

\subsection{Proposition~\ref{prop:visible_separator_mask_dominance}}
\label{app:proof_separator_mask_dominance}
\begin{proof}
In the second-order local model, both methods have the same unpenalized risk \(J_0\), and their risks at the local optima are \(J_0-A_o^2/Q_o\) and \(J_0-A_G^2/Q_G\), respectively.
Since
\[
    Q_G\ge B_{\mathrm{sep}} > \frac{A_G^2Q_o}{A_o^2},
\]
we have \(A_o^2/Q_o>A_G^2/Q_G\), proving the first claim within this approximation.

For a common strength \(\alpha\), the off-separator blocks cancel. The exact quadratic separator refit gives
\[
    J_{t,G}(\alpha)-J_{t,M}(\alpha) = \frac{\gamma_s^2\alpha}{(\gamma_s+\alpha h_s)^2} \left[ \frac{\alpha}{\gamma_s}(a_s^2-h_s^2v_s) -2A_{\mathrm{sep}} \right].
\]
For sufficiently large \(B_{\mathrm{sep}}\), this difference is positive whenever
\[
    \alpha>\alpha_\times := \frac{2A_{\mathrm{sep}}} {B_{\mathrm{sep}}-h_s^2v_s/\gamma_s}.
\]
Moreover,
\[
    \frac{\alpha_\times}{\alpha_G^{\mathrm{loc}}} \longrightarrow \frac{2A_{\mathrm{sep}}}{A_o+A_{\mathrm{sep}}}<1
\]
when \(A_o>A_{\mathrm{sep}}\). Thus, for sufficiently large \(B_{\mathrm{sep}}\), \(\alpha_\times<\alpha_G^{\mathrm{loc}}\), proving the common-strength claim.
\end{proof}

\subsection{Corollary~\ref{cor:kappa_scaling}}
\label{app:proof_kappa_scaling}
\begin{proof}
By~\eqref{eq:separator_effective_displacement},
\[
    d_{\mathrm{eff}} = \frac{\lambda+r_t^\star}{k}-s^\star \ge \kappa+\frac{\lambda+r_t^\star}{k}>0.
\]
Squaring and using \(B_{\mathrm{sep}}=h_s^2d_{\mathrm{eff}}^2/\gamma_s\) gives~\eqref{eq:strength}. Since \(Q_G\ge B_{\mathrm{sep}}\), \eqref{eq:localvalue} yields
\[
    \alpha_G^{\mathrm{loc}} \le \frac{A_G\gamma_s}{h_s^2(\kappa+(\lambda+r_t^\star)/k)^2}, \quad \Delta J_G^{\mathrm{loc}} \le \frac{A_G^2\gamma_s} {h_s^2(\kappa+(\lambda+r_t^\star)/k)^2}.
\]
These are \(O(\kappa^{-2})\) with the stated coefficients fixed.
\end{proof}

\subsection{Within-mode control under relaxation}
\label{app:proof_within_mode_relaxation}

Relaxing contraction on a separator tube also leaves tangential directions unpenalized. The following result addresses the resulting concern about unwanted within-mode expansion, assuming that the projected-score reference field is tangentially nonexpansive.

\begin{lemma}[Within-mode control under relaxation]
\label{lem:within_mode_relaxation}
Let $\mathcal T_t\subseteq\mathcal U_t$ be a separator tube relaxed by the separator-aware mask, with normal $n$, and set $P=I-nn^\top$. Suppose $P\operatorname{sym}\nabla v_{\beta_t^\star,t}P\preceq0$ on $\mathcal T_t$, and define
\[
L_t:= \sup_{\delta\ne0}\frac{\int_{\mathcal T_t} \|\nabla(K_t\Phi_t\delta)\|_F^2\rho_t(x)\,dx}{\delta^\top\Sigma_t\delta}<\infty.
\]
Then every $\beta\in\mathbb R^p$ satisfies
\[
\int_{\mathcal T_t} [\lambda_{\max}(P\operatorname{sym}\nabla v_{\beta,t}P)]_+^2 \rho_t(x)\,dx \le L_t(\beta-\beta_t^\star)^\top \Sigma_t(\beta-\beta_t^\star).
\]
\end{lemma}

\begin{proof}
Let $\delta=\beta-\beta_t^\star$. Since $v_{\beta,t}=v_{\beta_t^\star,t}-K_t\Phi_t\delta$ and the projected reference field is tangentially nonexpansive,
\[
[\lambda_{\max}(P\operatorname{sym}\nabla v_{\beta,t}P)]_+\le \|P\operatorname{sym}\nabla(K_t\Phi_t\delta)P\|_{\mathrm{op}} \le \|\nabla(K_t\Phi_t\delta)\|_F.
\]
Squaring, integrating over $\mathcal T_t$, and applying the definition of $L_t$ proves the claim.
\end{proof}

For the masked refit, the expected squared tangential expansion is at most $L_tJ_{t,M}(\alpha)$. Thus, a small product $L_tJ_{t,M}(\alpha)$ limits unwanted expansion in mean square. Strict tangential contraction would additionally require a strict tangential contraction margin in the reference field and uniform Jacobian error smaller than that margin.

\end{document}